\documentclass[a4paper,11pt]{article}
\usepackage[utf8]{inputenc}
\usepackage{a4wide}
\usepackage{algorithm}
\usepackage{algorithmic}
\usepackage{latexsym,amsfonts,amsmath,amssymb,mathrsfs,url,amsthm}
\usepackage{aliascnt}
\usepackage{mathtools}
\usepackage{dsfont}
\usepackage{color,graphicx}
\usepackage{flafter}
\usepackage{placeins}
\usepackage{lipsum}
\usepackage{subcaption}
\usepackage{hyperref}
\usepackage{cleveref}
\usepackage{xcolor}
\usepackage{booktabs}

\newtheorem{theorem}{Theorem}[section]

\newaliascnt{lemma}{theorem}
\newtheorem{lemma}[lemma]{Lemma}
\aliascntresetthe{lemma}

\newaliascnt{example}{theorem}

\aliascntresetthe{example}

\newaliascnt{remark}{theorem}
\newtheorem{remark}[remark]{Remark}
\aliascntresetthe{remark}

\newaliascnt{definition}{theorem}

\aliascntresetthe{definition}

\newaliascnt{corollary}{theorem}
\newtheorem{corollary}[corollary]{Corollary}
\aliascntresetthe{corollary}

\newaliascnt{proposition}{theorem}

\aliascntresetthe{proposition}

\crefname{theorem}{theorem}{theorems}
\crefname{lemma}{lemma}{lemmas}
\crefname{example}{example}{examples}
\crefname{remark}{remark}{remarks}
\crefname{definition}{definition}{definitions}
\crefname{corollary}{corollary}{corollaries}
\crefname{proposition}{proposition}{propositions}

\mathtoolsset{showonlyrefs}

\newcommand{\FF}{\mathbb{F}}

\newcommand{\QQ}{\mathbb{Q}}
\newcommand{\RR}{\mathbb{R}}
\newcommand{\ZZ}{\mathbb{Z}}
\newcommand{\LC}{\mathrm{LC}}
\newcommand{\Bcal}{\mathcal{B}}
\newcommand{\Ecal}{\mathcal{E}}
\DeclareMathOperator{\spanop}{span}

\DeclareMathOperator{\ror}{ror}
\DeclareMathOperator{\parity}{par}
\DeclareMathOperator{\Law}{Law}
\DeclareMathOperator{\Unif}{Unif}

\allowdisplaybreaks
\title{Linear complexity spectra and Walsh bounds for permuted congruential generators}
\author{Takashi Goda\thanks{Graduate School of Information Science and Technology, The University of Tokyo, 7-3-1 Hongo, Bunkyo-ku, Tokyo 113-8656, Japan (\url{takashigoda@g.ecc.u-tokyo.ac.jp}).}}
\date{\today}

\begin{document}

\maketitle

\begin{abstract}
    We study linear relations and selected correlations among the output bits of permuted congruential generators, a family of pseudorandom number generators. For a class of output transformations with state-dependent rotations, we determine the linear complexity of every nonzero linear projection, together with the multiplicity of each complexity value. The result holds for every compatible single-cycle state transition, including full-period linear congruential generators modulo powers of two. Gaps in this spectrum yield a criterion excluding nontrivial affine relations involving different output coordinates at different times. Applied to \texttt{PCG32} and \texttt{PCG64}, the criterion shows that no such relation involving bits from at most $2^{44}$ and $2^{121}$ consecutive outputs, respectively, holds throughout a full period. We also obtain bounds on selected Walsh correlations between consecutive outputs of \texttt{PCG32}. For the standard multiplier and every fixed odd increment, the joint distribution of the even- and odd-position output parities at two consecutive times has total variation distance less than $4.946\times10^{-5}$ from the uniform distribution on $\FF_2^4$ when the initial state is uniformly distributed over the state space. These correlation bounds are certified by exact finite computations after a reduction of the state space.
\end{abstract}

%%%%%%%%%%%%%%%%%%%%%%%%%%%%%%%%%%%%%%%%%%%%%%%%%%
\section{Introduction}
Pseudorandom number generators (PRNGs) are widely used in scientific computing and many other applications. Permuted congruential generators (PCGs), introduced by O'Neill \cite{O14}, form one such family. The \texttt{PCG64} variant is the default bit generator used by the \texttt{default\_rng} function in NumPy \cite{H20,NumPyRandomGenerator}. PCGs combine the state transition of a classical linear congruential generator (LCG) with an inexpensive nonlinear output transformation based on simple bit operations such as XOR, shifts, and state-dependent rotations.

The statistical performance of PCGs has been evaluated using standard empirical test batteries. In particular, in her original paper \cite{O14}, O'Neill reported that the rotation-based variants considered here pass the \texttt{BigCrush} battery from \texttt{TestU01} \cite{LS07}. These results suggest good statistical behavior for the tested samples and complement a theoretical analysis of the structure of the output sequences. 

Several theoretical properties follow from the PCG construction. For the LCG-based variants \texttt{PCG-XSH-RR 64/32} and \texttt{PCG-XSL-RR 128/64}, referred to as \texttt{PCG32} and \texttt{PCG64} throughout this paper, fixing an odd increment of the underlying LCGs gives periods of $2^{64}$ and $2^{128}$, respectively. Their output maps are balanced, so every possible output word occurs equally often over a full period. Extended PCG constructions can also provide higher-dimensional equidistribution by introducing additional state \cite{O14}. Period and one-dimensional uniformity alone, however, do not determine which exact linear relations can hold among bits taken from different outputs, or how closely selected output blocks approximate a uniform distribution.

PCGs have also been studied from the perspectives of prediction and output scrambling. Bouillaguet, Martinez, and Sauvage \cite{BMS20} developed practical seed-recovery algorithms for \texttt{PCG-XSL-RR 128/64}, including the case of an unknown increment. Draper and Mascagni \cite{DM25} extended PCG output scramblers to other classes of generators and evaluated their statistical performance and computational cost.

The effect of nonlinear output transformations has been studied for practical PRNGs. Blackman and Vigna \cite{BV21} use the theory of filtered linear feedback shift registers to analyze scramblers applied to $\FF_2$-linear generators. Haramoto, Matsumoto, and Saito \cite{HMS22} analyzed planar structures in suitably selected triples of consecutive \texttt{xorshift128+} outputs, illustrating that structured dependencies can persist after a nonlinear output transformation.

Linear complexity is a classical measure of the algebraic structure of a binary sequence \cite{M69,R86}. It is defined as the length of the shortest linear feedback shift register that generates the sequence, or equivalently, the order of its shortest linear recurrence over the two-element field $\FF_2$. For generators based on arithmetic modulo powers of two, compatible state transitions, also known as $T$-functions, provide a framework for analyzing their coordinate sequences \cite{KS04}. Linear relations among coordinate sequences of broad classes of $T$-functions have also been investigated \cite{SAL12}. For generators producing several bits at each step, a large linear complexity for each output bit does not by itself exclude relations involving different output coordinates at different times.

Despite the widespread use of PCGs, rigorous results on dependencies among their successive outputs remain limited. In this paper, we determine the linear complexity of every nonzero linear projection of a class of output functions with state-dependent rotations, together with the multiplicity of each complexity value. The result applies to compatible single-cycle state transitions, including full-period LCGs modulo powers of two. We then show how gaps in this spectrum exclude affine relations that mix arbitrary output coordinates and time shifts. When applied to \texttt{PCG32} and \texttt{PCG64}, this criterion proves that no nontrivial affine relation involving bits from at most $2^{44}$ and $2^{121}$ consecutive outputs, respectively, holds identically throughout the full period. These bounds concern exact identities over the full period; quantitative estimates for the distribution of output blocks require a separate analysis.

We also obtain quantitative bounds on selected Walsh correlations between consecutive outputs of \texttt{PCG32}. For the standard multiplier and every fixed odd increment of the underlying LCG, the four-bit vector formed by the parities of the even- and odd-position bits of two consecutive output words has total variation distance less than $4.946\times10^{-5}$ from the uniform distribution, when the initial state is uniformly distributed over the state space. These bounds are certified by exact finite computations after a reduction of the state space. They complement the structural results by quantifying selected dependencies that are not controlled by the absence of exact affine relations alone.

The remainder of this paper is organized as follows. In Section~\ref{sec:PCG}, we recall the construction of \texttt{PCG32} and \texttt{PCG64} and introduce the output projections to be studied. Section~\ref{sec:filters} gives a formula for the linear complexity of Boolean filters on compatible cycles. We use this formula in Section~\ref{sec:spectrum} to determine the projection spectra of a class of rotation-based output transformations, including the two PCG variants. Section~\ref{sec:windows} derives bounds on the length of affine relations among consecutive outputs. Section~\ref{sec:walsh} establishes the Walsh bounds for \texttt{PCG32} and describes the computations used to certify them. Section~\ref{sec:conclusion} discusses further questions.

%%%%%%%%%%%%%%%%%%%%%%%%%%%%%%%%%%%%%%%%%%%%%%%%%%
\section{Permuted congruential generators}\label{sec:PCG}
Throughout this paper, all linear algebra and Boolean polynomials are over $\FF_2$ unless otherwise stated. Bits are numbered from zero, starting with the least significant bit. For an integer $p\ge1$, we identify each element of $\ZZ/2^p\ZZ$ with the vector in $\FF_2^p$ given by the binary expansion of its representative in $\{0,\ldots,2^p-1\}\subset \ZZ$. Thus, for a state $x$, we write $x=\sum_{i=0}^{p-1}x_i2^i$, where $x_i\in\{0,1\}$ for $0\le i<p$. We set $x_i=0$ for $i\ge p$. Integer arithmetic in $\ZZ/2^p\ZZ$ is distinguished from coordinatewise arithmetic in $\FF_2^p$.

Here we recall the two PCG variants considered in this paper and introduce the output sequences to be studied. We first describe the state transition and output transformation separately, since they play different roles in the subsequent analysis.

\subsection{State transition and output transformations}
The state sequence is generated by the LCG
\begin{align}\label{eq:LCG}
    X_{n+1}=aX_n + c \pmod {2^p},\qquad n\ge 0,
\end{align}
with a fixed initial state $X_0$ and a fixed odd increment $c$. The condition $a\equiv 1 \pmod 4$ ensures that every state occurs exactly once in a cycle of length $N=2^p$; see \cite[Theorem~1]{HD62}. The standard multipliers for the two PCG variants are 
\begin{align*}
    a_{32} & = 6364136223846793005,\\
    a_{64} & = 47026247687942121848144207491837523525,
\end{align*}
with state widths $p=64$ and $p=128$, respectively. These multipliers are listed in \cite[Section~3.3.4, Table~1 and p.~108]{K98} and \cite[Table~4]{L99}, respectively, and are used in the PCG reference implementation~\cite{ONeillPCGC}.

For $z=(z_0,\ldots,z_{w-1})\in \FF_2^w$, let $\ror_w(z,r)$ denote the right cyclic rotation of $z$ by $r$ positions, so that 
\[ [\ror_w(z,r)]_j = z_{(j+r)\bmod w}, \qquad 0\le j< w.\]
The output transformation for \texttt{PCG32}, namely \texttt{PCG-XSH-RR 64/32}, is
\begin{align}\label{eq:PCG32}
    Y^{(32)}(x) = \ror_{32}\left( (x_{j+27}+x_{j+45})_{j=0}^{31}, \left\lfloor \frac{x}{2^{59}}\right\rfloor\right),
\end{align}
where $x_i\in \{0,1\}$. We set $x_i=0$ for $i\ge64$. Here the first argument is obtained by a fixed xorshift and truncation, and the five most significant state bits determine the rotation. For \texttt{PCG64}, namely \texttt{PCG-XSL-RR 128/64}, the output transformation is
\begin{align}\label{eq:PCG64}
    Y^{(64)}(x) = \ror_{64}\left( (x_{j}+x_{j+64})_{j=0}^{63}, \left\lfloor \frac{x}{2^{122}}\right\rfloor\right).
\end{align}
In this case, the lower and upper halves of the state are added coordinatewise, and the six most significant state bits determine the rotation. These are the output transformations described in \cite[Sections~6.3.1 and 6.3.3]{O14}.

We write $Y_n=Y(X_n)\in \FF_2^w$, with $(p,w)=(64,32)$ or $(128,64)$, when the variant is clear from the context. Both output maps are balanced: each output word has exactly $2^{p-w}$ preimages. For \texttt{PCG32}, this follows by fixing the rotation bits and the lowest $27$ state bits; the remaining $32$ bits are then uniquely determined by the output, working from the highest bit downward. For \texttt{PCG64}, fixing the upper half of the state determines the rotation and allows the lower half to be recovered uniquely from the output. Consequently, $Y_n$ is uniformly distributed on $\FF_2^w$ when $X_n$ is uniformly distributed on the state space.

\subsection{Linear projections and consecutive outputs}
For $\alpha=(\alpha_0,\ldots,\alpha_{w-1})\in \FF_2^w$, let us consider the binary sequence given by
\begin{align}\label{eq:parity}
    s_n^{(\alpha)} = \alpha \cdot Y_n = \sum_{j=0}^{w-1}\alpha_j Y_{n,j},\qquad n\ge 0.
\end{align}
Thus, $s_n^{(\alpha)}$ is the parity of the output bits selected by $\alpha$. A coordinate vector selects one output bit, whereas the all-ones vector selects the parity of the whole output word. Our first aim is to determine the linear complexity of \eqref{eq:parity} for every nonzero $\alpha$, together with the number of projections attaining each value. We call this collection, including multiplicities, the \emph{linear complexity spectrum}.

We then use this spectrum to study affine relations among bits from consecutive output words. Such a relation may select a different set of bits at each time, so it need not be a recurrence for any one of the sequences in \eqref{eq:parity}. The final part of this paper considers selected correlations between two consecutive outputs of \texttt{PCG32}. Throughout these analyses, an average over a complete cycle is equivalently an average over a uniformly distributed initial state, with the increment $c$ held fixed.

In the next section, we give a formula for the linear complexity of a Boolean function evaluated along the state cycle. We establish this formula for a class of state transitions containing \eqref{eq:LCG}, and then apply it to a class of output transformations containing \eqref{eq:PCG32} and \eqref{eq:PCG64}.

%%%%%%%%%%%%%%%%%%%%%%%%%%%%%%%%%%%%%%%%%%%%%%%%%%
\section{Boolean filters on compatible cycles}\label{sec:filters}

Each linear projection of an output transformation in Section~\ref{sec:PCG} is a Boolean function of the state bits. To analyze these projection sequences, we first establish a formula for the linear complexity of a Boolean function evaluated along a state cycle. The formula applies to every compatible single-cycle transition, and thus allows us to study the output transformation without specifying an LCG multiplier $a$.

\subsection{Compatible state transitions and linear complexity}
Let $p\ge 1$ and $N=2^p$. A map $T:\ZZ/2^p\ZZ\to\ZZ/2^p\ZZ$ is \emph{compatible} if $x\equiv y\pmod{2^j}$ implies $T(x)\equiv T(y)\pmod{2^j}$ for every $0\le j\le p$. Thus, the lowest $j$ bits of $T(x)$ depend only on the lowest $j$ bits of $x$. We assume that $T$ is a permutation consisting of a single cycle of length $N$. The affine transition in \eqref{eq:LCG} is compatible for all integers $a,c$, and the assumptions on $a,c$ made there ensure the single-cycle property. Compatible maps and their binary sequences have been studied in \cite{KS04,A06,ZW06}. We fix an initial state $X_0\in\ZZ/2^p\ZZ$ and write $X_n=T^n(X_0)$ for $n\ge0$. For a Boolean function $f: \FF_2^p \to \FF_2$, the sequence $(f(X_n))_{n\ge 0}$ is called the output of the \emph{Boolean filter} $f$.

We now recall the definition of linear complexity in a form suited to these periodic sequences; see also \cite{M69,R86,GC83}. For a nonzero $N$-periodic binary sequence $s=(s_n)_{n\ge 0}$, its minimal polynomial is the monic polynomial $m_s(z)=z^L+a_{L-1}z^{L-1}+\cdots + a_1z +a_0$ of least degree such that 
\[ s_{n+L}+\sum_{j=0}^{L-1}a_j s_{n+j}=0\qquad \text{for every $n\ge 0$}. \]
Its linear complexity is $\LC(s)=L$. For the zero sequence, we set $m_0(z)=1$ and $\LC(0)=0$. Here, $N$-periodicity means that $N$ is a period; the least period may be a proper divisor of $N$.

Let $\Ecal$ denote the time-shift operator, defined by $(\Ecal s)_n=s_{n+1}$. For a polynomial $q(z)=\sum_j q_jz^j$, we write $q(\Ecal)=\sum_j q_j\Ecal^j$, where $\Ecal^0$ is the identity operator. The recurrence above is then equivalent to $m_s(\Ecal)s=0$. Since $s$ is $N$-periodic, $(\Ecal^N-1)s=0$, so $m_s(z)$ divides $z^N-1$. As $N=2^p$, we have $z^N-1=(z+1)^N$ in $\FF_2[z]$. It follows that $m_s(z)=(z+1)^L$, where $L=\LC(s)$. 

Set $\Delta=\Ecal+1$, so that $(\Delta s)_{n} = s_{n+1}+s_n$. For $s \ne 0$ and $L = \LC(s)$, the preceding observation gives
\[ \Delta^Ls=0, \qquad \Delta^{L-1}s\ne0. \]
In particular,
\begin{align}\label{eq:LC_for_Delta}
    \LC(\Delta^k s)=L-k, \qquad 0\le k<L,
\end{align}
because $\Delta^ks$ is annihilated by $\Delta^{L-k}$ but not by $\Delta^{L-k-1}$.

We will also use the following consequence. If nonzero $N$-periodic sequences $s^{(1)},\ldots,s^{(r)}$ have pairwise distinct linear complexities, then
\begin{align}\label{eq:LC_for_sum}
    \LC\left( \sum_{i=1}^{r}s^{(i)}\right)=\max_{1\le i\le r}\LC(s^{(i)}).
\end{align}
Indeed, if the largest complexity is $L$, applying $\Delta^{L-1}$ to the sum annihilates every other term and leaves a nonzero sequence, whereas $\Delta^L$ annihilates the entire sum.

\subsection{A formula in terms of the algebraic normal form}
Consider a nonzero Boolean function $f: \FF_2^p \to \FF_2$ with algebraic normal form (ANF)
\[ f(x_0,\ldots,x_{p-1}) = \sum_{S\subseteq \{0,\ldots,p-1\}}c_S\prod_{i\in S}x_i, \]
where $c_S\in\FF_2$ and the empty product is understood as $1$. We define its largest binary monomial index by
\[ W(f) = \max_{c_S\ne 0}\sum_{i\in S}2^i. \]
The binary index $\sum_{i\in S}2^i$ encodes the set of variables occurring in a monomial, whereas its total degree is $|S|$. The next lemma shows that this index determines the linear complexity.

\begin{lemma}\label{lem:LC_W}
    Let $T$ be a compatible single-cycle map on $p$ bits and let $X_n=T^n(X_0)$. For every nonzero Boolean function $f:\FF_2^p\to\FF_2$, we have
    \begin{align}\label{eq:LC_W}
        \LC((f(X_n))_{n\ge0})=W(f)+1.
    \end{align}
\end{lemma}
\begin{proof}
For each $0\le j\le p$, compatibility allows $T$ to be reduced modulo $2^j$. Since the orbit of $T$ visits every state, its reduction visits every residue modulo $2^j$. Thus, the induced map is a single cycle of length $2^j$, and $X_n\bmod2^j$ depends only on $n\bmod2^j$. Consequently, the orbit map $n\mapsto X_n$, viewed as a map on $\ZZ/2^p\ZZ$, is a compatible bijection.

Let $n_i$ and $x_i(n)$ denote the $i$-th binary digits of $n$ and $X_n$, respectively. Compatibility of the orbit map implies that $x_i(n)$ depends only on $n_0,\ldots,n_i$. For $0\le\ell<2^i$, compatibility and bijectivity modulo $2^{i+1}$
give
\[
    X_{\ell+2^i}\equiv X_\ell\pmod{2^i},
    \qquad
    X_{\ell+2^i}\not\equiv X_\ell\pmod{2^{i+1}}.
\]
Thus the $i$-th bits of these two states differ, so
$x_i(\ell+2^i)=x_i(\ell)+1$. By defining
\[
    h_i(n_0,\ldots,n_{i-1})
    =x_i\left(\sum_{j=0}^{i-1}n_j2^j\right),
\]
we obtain
\[
    x_i(n)=n_i+h_i(n_0,\ldots,n_{i-1}),
    \qquad 0\le i<p.
\]
For $i=0$, the sum is empty and $h_0=x_0(0)$ is constant.

For $S\subseteq\{0,\ldots,p-1\}$, put $M_S=\sum_{i\in S}2^i$. Expanding the substituted monomial gives
\[
    \prod_{i\in S}x_i(n)
    =
    \prod_{i\in S}n_i
    +
    \sum_{\emptyset\ne A\subseteq S}
        \left(\prod_{i\in S\setminus A}n_i\right)
        \left(\prod_{i\in A}h_i\right).
\]
Fix a nonempty $A\subseteq S$ and put $k=\max_{j\in A} j$. The corresponding summand contains the factors $n_j$ for $j\in S$ with $j>k$, while all its remaining factors depend only on $n_0,\ldots,n_{k-1}$. In particular, it does not depend on $n_k$. After reducing products using $n_j^2=n_j$, every monomial $\prod_{j\in U}n_j$ in this summand therefore has a binary index satisfying
\[
    \sum_{j\in U}2^j
    \le \sum_{\substack{j\in S\\j>k}}2^j+\sum_{j=0}^{k-1}2^j
    <  \sum_{\substack{j\in S\\j>k}}2^j+2^k
    \le M_S.
\]
Here the strict inequality follows from $\sum_{j=0}^{k-1}2^j=2^k-1<2^k$. Hence $\prod_{i\in S}n_i$ retains coefficient $1$, and every other monomial has a strictly smaller binary index. Applying this to the ANF of $f$, the monomial of index $W(f)$ survives, while all other monomials have smaller indices. Thus the largest binary monomial index is preserved.

For each integer $j$ with $0\le j<N$, define the binary binomial sequence $B_j=(B_j(n))_{n\ge0}$ by
\[
    B_j(n)=\binom{n}{j}\bmod2,
\]
where we use the convention that $\binom{n}{j}=0$ for $0\le n<j$. In particular, $B_0$ is the constant-one sequence. Writing $j=\sum_{i=0}^{p-1}j_i2^i$, Lucas's congruence gives, for every $n\ge0$,
\[
    B_j(n)=\prod_{\substack{0\le i<p\\j_i=1}}n_i.
\]
Only the lowest $p$ bits of $n$ enter this expression, so
each $B_j$ is $N$-periodic. The preservation of the largest binary monomial index implies that 
\[
f(X_n)=\sum_{j=0}^{M}b_jB_j(n),
\qquad
M=W(f),\quad b_j\in\FF_2,\quad b_M=1.
\]
Pascal's identity gives
\begin{align*}
    (\Delta B_j)(n) & = B_j(n+1)+B_j(n)=\left( \binom{n+1}{j}+\binom{n}{j}\right) \bmod 2 \\
    & = \binom{n}{j-1}\bmod 2 =B_{j-1}(n),
\end{align*}
for $1\le j<N$, and $\Delta B_0=0$. Since $B_0$ is the constant-one sequence, we have $\Delta^jB_j=B_0\ne0$ and $\Delta^{j+1}B_j=0$. Thus, $\LC(B_j)=j+1$ and \eqref{eq:LC_for_sum} shows that the complexity of the above sum is $M+1$. See also \cite[Theorem~13 and Corollary~14]{CF19} for the linear complexities of binomial sequences. This proves \eqref{eq:LC_W}.
\end{proof}

In particular, the complexity in \eqref{eq:LC_W} depends on the Boolean function $f$ but not on the choice of the compatible single-cycle transition or the initial state. We use this observation in the next section to compute the entire spectrum from the output transformation. 

%%%%%%%%%%%%%%%%%%%%%%%%%%%%%%%%%%%%%%%%%%%%%%%%%%
\section{Linear complexity spectra of rotation filters}\label{sec:spectrum}

The two PCG output functions introduced in Section~\ref{sec:PCG} are instances of the following construction. Let $m,q\ge 1$, put $w=2^q$ and $p=m+q$, and write a state as $(x_0,\ldots,x_{m-1}, r_0,\ldots,r_{q-1})$. The upper $q$ bits determine the rotation amount $r=\sum_{k=0}^{q-1}r_k2^k$. For fixed vectors $b_i,c_k\in \FF_2^w$, define
\begin{align}\label{eq:word_rotate}
    Z(x,r)=\sum_{i=0}^{m-1}x_ib_i+\sum_{k=0}^{q-1}r_kc_k,\qquad Y(x,r)=\ror_w(Z(x,r),r).
\end{align}
Thus, the word to be rotated is a linear function of the $p$ state bits. The rotation amount depends on the upper $q$ bits, which may also occur in that word.

Let $(X_n)_{n\ge 0}$ be the orbit of a compatible single-cycle map on $p$ bits, and write $Y_n=Y(X_n)$. For a nonzero vector $\alpha\in \FF_2^w$, put
\[ s^{(\alpha)} = (\alpha\cdot Y_n)_{n\ge 0},\qquad L_{\alpha}=\LC(s^{(\alpha)}). \]
We determine the linear complexity spectrum introduced in Section~\ref{sec:PCG}. Distributions of linear complexity also arise in the analysis of multi-output filtering models \cite{WTMG17}. For $v\in \FF_2^w$, we write $\parity(v)=\sum_{j=0}^{w-1}v_j$ for its parity, and use the same notation for the parity of the binary expansion of a nonnegative integer.

\begin{theorem}\label{thm:LC_distribution}
    Let $m,q\ge1$, and set $w=2^q$ and $p=m+q$. Consider the output function defined above. Suppose that $\parity(c_{q-1})=1$ and $b\coloneqq \max\{0\le i<m\mid \parity(b_i)=1\}$ exists. Set $D=2^m$ and $Q=2^b$. Then, for every compatible single-cycle state transition and every integer $t$ with $w/2\le t<w$, we have
    \begin{equation}\label{eq:LC_distribution}
    \begin{aligned}
        \#\left\{
            \alpha\in\FF_2^w\setminus\{0\}
            \mid L_{\alpha}=tD+1
        \right\}
        &=2^{2t-w},\\
        \#\left\{
            \alpha\in\FF_2^w\setminus\{0\}
            \mid L_{\alpha}=tD+Q+1
        \right\}
        &=2^{2t-w+1}.
    \end{aligned}
\end{equation}
    These are the only possible values of $L_{\alpha}$ for $\alpha\ne 0$. The minimum is $2^{p-1}+1$, attained only by the all-ones vector $\alpha$. The maximum is $(w-1)D+Q+1$, attained precisely when $\alpha$ has an odd number of nonzero coordinates.
\end{theorem}

The assumptions concern only the parities of the coefficient vectors in the unrotated word. In particular, the resulting spectrum is independent of the choice of the compatible single-cycle state transition. 

\begin{proof}[Proof of Theorem~\ref{thm:LC_distribution}]
    We identify $v=(v_0,\ldots,v_{w-1})\in \FF_2^w$ with the polynomial $\sum_{j=0}^{w-1}v_jz^j$ in
    \[ R=\FF_2[z]/(z^w-1) = \FF_2[z]/((z+1)^w).  \]
    Since $z^w=1$ in $R$, the element $z$ is invertible with $z^{-1}=z^{w-1}$, and exponents of $z$ are reduced modulo $w$. Thus right rotation by $r$ corresponds to multiplication by $z^{-r}$. Let $B_i$ and $C_k$ be the polynomials corresponding to $b_i$ and $c_k$. Every $P\in R$ has a unique representation
    \[ P=\sum_{j=0}^{w-1}p_j z^j,\qquad p_j\in \FF_2. \]
    For $\alpha\in \FF_2^w$, we define
    \[ \langle \alpha,P\rangle = \sum_{j=0}^{w-1}\alpha_j p_j. \]
    Thus, $\langle \alpha,P\rangle$ is the usual dot product of $\alpha$ with the coefficient vector $(p_0,\ldots,p_{w-1})$ of $P$. In particular, $\langle\alpha,B_i\rangle=\alpha\cdot b_i$ and $\langle\alpha,C_k\rangle=\alpha\cdot c_k$.

    We now expand each output bit in ANF and collect the coefficients as elements of $R$. Under the above identification, the output function is
    \[
        Y(x,r) = \sum_{j=0}^{w-1}Y_j(x,r)z^j=z^{-r}\left(\sum_{i=0}^{m-1}x_iB_i+\sum_{k=0}^{q-1}r_kC_k\right).
    \]
    For each integer $t$ with $0\le t<w$, write $t=\sum_{k=0}^{q-1}t_k2^k$ and define
    \[  \rho_t(r)=\prod_{k:t_k=1}r_k, \qquad \rho_0(r)=1. \]
Thus $t$ indexes the square-free monomials in the rotation bits.

Since $Y$ is affine in $x$ for each fixed $r$, its coordinatewise ANF can be written as
\[
    Y(x,r) = \sum_{i=0}^{m-1}\sum_{t=0}^{w-1}R_{i,t}\, x_i\rho_t(r) + \sum_{t=0}^{w-1}P_t\rho_t(r),
\]
where $R_{i,t},P_t\in R$. If $R_{i,t}=\sum_{j=0}^{w-1}a_jz^j$, then $a_j$ is the coefficient of $x_i\rho_t(r)$ in the ANF of the output bit $Y_j$. The coefficients of $\rho_t(r)$ are collected in $P_t$ in the same way.

We will show that
\begin{align}
    R_{i,t} & = z^{-t}B_i(z+1)^t, \label{eq:R_it}\\
    P_t & = z^{-t}\sum_{k:t_k=1}C_k(z+1)^{t-2^k}. \label{eq:P_t}
\end{align}
To see this, write $s\subseteq t$ when every nonzero binary digit of $s$ is also a nonzero digit of $t$. The coefficient of $\rho_t$ in an $R$-valued function of the rotation bits is the sum of its values at all $s\subseteq t$, as follows by applying the Boolean ANF coefficient formula coordinatewise. The coefficient of $x_i\rho_t(r)$ is therefore
\begin{align*}
    R_{i,t} & = \sum_{s\subseteq t}z^{-s}B_i = B_i\prod_{k:t_k=1}\left(1+z^{-2^k}\right)\\ 
    & = B_i\prod_{k:t_k=1}\left(z^{-2^k}(z+1)^{2^k}\right) =z^{-t}B_i(z+1)^t,
\end{align*}
where we used the identity $1+z^{2^k}=(z+1)^{2^k}$ in characteristic two and $t=\sum_{k:t_k=1}2^k$. This proves \eqref{eq:R_it}.
For the term $r_kC_k$, the same sum is restricted to $s_k=1$. It is zero unless $t_k=1$; otherwise it equals $z^{-t}C_k(z+1)^{t-2^k}$. Summing over $k$ proves \eqref{eq:P_t}. In particular, $P_0=0$.

For a nonzero $P\in R$, let $\nu(P)$ be the least exponent of $z+1$ with a nonzero coefficient when $P$ is expressed in the basis $1,z+1,\ldots,(z+1)^{w-1}$. Multiplication by an element $U\in R$ with $U(1)=1$ preserves $\nu$, since its constant coefficient in this basis is $1$. Put $D_t=R_{b,t}$ for $w/2\le t<w$. The parity conditions on $b_i,c_k$ assumed in the theorem imply $B_b(1)=C_{q-1}(1)=1$, and hence
\[ \nu(D_t)=t,\qquad \nu(P_t)=t-\frac{w}{2}.\]
For the second equality, note that $t\ge w/2=2^{q-1}$ implies $t_{q-1}=1$. Thus the term $k=q-1$ is present in \eqref{eq:P_t} and has order $t-w/2$, whereas every other nonzero term has strictly larger order. The $w$ polynomials
\begin{align}\label{eq:ordered_basis}
    D_{w-1},P_{w-1},D_{w-2},P_{w-2},\ldots,D_{w/2},P_{w/2}
\end{align}
therefore have pairwise distinct orders, covering $0,\ldots,w-1$. They are linearly independent; in a nonzero linear combination, the term of least order cannot cancel. Consequently, they form a basis of $R$. 

Fix $\alpha\ne 0$. Pairing the ANF expansion with $\alpha$ gives
\[
    \alpha\cdot Y(x,r)
    =
    \sum_{i=0}^{m-1}\sum_{t=0}^{w-1}
        \langle\alpha,R_{i,t}\rangle x_i\rho_t(r)
    +
    \sum_{t=0}^{w-1}
        \langle\alpha,P_t\rangle\rho_t(r).
\]
The binary indices of $\rho_t(r)$ and $x_i\rho_t(r)$ are $tD$ and $tD+2^i$, respectively. Consider the first nonzero pairing of $\alpha$ with the ordered basis \eqref{eq:ordered_basis}. Suppose this occurs at rotation index $t$. The polynomials $D_{t+1},\ldots,D_{w-1}$ have respective orders $t+1,\ldots,w-1$, so they form a basis of the ideal $((z+1)^{t+1})$. Hence $\alpha$ pairs to zero with every element of this ideal. For every $s>t$, all coefficients $R_{i,s}$ belong to this ideal, and $\langle \alpha,P_s\rangle=0$ by the choice of $t$. Therefore, no monomial with rotation index greater than $t$ survives in the ANF of $\alpha\cdot Y$.

If $\langle \alpha,D_t\rangle=1$, the monomial $x_b\rho_t(r)$ survives. For $i>b$, the definition of $b$ gives $B_i(1)=0$, so $R_{i,t}\in ((z+1)^{t+1})$ and its pairing with $\alpha$ vanishes. The largest surviving binary monomial index is therefore $tD+Q$. If instead $\langle \alpha,D_t\rangle=0$, then $\langle \alpha,P_t\rangle=1$. In this case, $\alpha$ pairs to zero with $D_t,D_{t+1},\ldots,D_{w-1}$, which form a basis of the ideal $((z+1)^t)$. Since every $R_{i,t}$ belongs to this ideal, its pairing with $\alpha$ vanishes. The largest surviving monomial is $\rho_t(r)$, with binary index $tD$. In both cases, monomials with smaller rotation index have binary index less than $tD$. Lemma~\ref{lem:LC_W} now gives the two complexity values in \eqref{eq:LC_distribution}.

Since \eqref{eq:ordered_basis} is a basis of $R$ and the coefficient pairing is nondegenerate, the map sending $\alpha$ to its $w$ pairings with this ordered basis is a bijection of $\FF_2^w$. Thus, for $1\le j\le w$, exactly $2^{w-j}$ vectors have their first nonzero pairing at position $j$: the first $j-1$ pairings are zero, the $j$-th is one, and the remaining $w-j$ pairings are arbitrary. The positions of $D_t$ and $P_t$ are $2(w-1-t)+1$ and $2(w-1-t)+2$, which give the stated multiplicities. The multiplicities sum to
\[
    \sum_{t=w/2}^{w-1}
        \left(2^{2t-w}+2^{2t-w+1}\right)
    =3\sum_{j=0}^{w/2-1}4^j
    =2^w-1,
\]
so all nonzero projections are included.

For the all-ones vector $\alpha$, the projection is the parity of $Z$. Its highest state bit is $r_{q-1}$, by $\parity(c_{q-1})=1$, so Lemma~\ref{lem:LC_W} gives complexity $2^{p-1}+1$. The multiplicity formula shows that this minimum is unique. Finally, 
\[ D_{w-1}=(z+1)^{w-1}=1+z+\cdots+z^{w-1},\]
because multiplication of $(z+1)^{w-1}$ by a polynomial $U$ is the same as multiplication by $U(1)$ in $R$, and the multiplier $z^{-(w-1)}B_b$ has value $1$ at $z=1$. Thus, $\langle \alpha,D_{w-1}\rangle$ is the parity of $\alpha$, which proves the characterization of the maximum.
\end{proof}

For \texttt{PCG32}, the rotation uses the five highest state bits, so $m=59$ and $q=5$. Rotation preserves parity, and cancellation in \eqref{eq:PCG32} gives
\begin{align}\label{eq:parity_PCG32}
    \parity(Y(x)) = \sum_{i=27}^{44}x_i+\sum_{i=59}^{63}x_i.
\end{align}
Thus the coefficient of the highest rotation bit has odd parity, and $b=44$ is the highest lower-state index with odd coefficient parity. For \texttt{PCG64}, we have $m=122$ and $q=6$. The parity of the unrotated word in \eqref{eq:PCG64} is $\sum_{i=0}^{127}x_i$, so the assumptions of Theorem~\ref{thm:LC_distribution} hold with $b=121$. Substituting these values, we obtain the following corollary.

\begin{corollary}
    For \texttt{PCG32}, the linear complexity spectrum is 
    \begin{equation*}
    \begin{aligned}
        \#\left\{
            \alpha\in\FF_2^{32}\setminus\{0\}
            \mid L_{\alpha}=t2^{59}+1
        \right\}
        &=2^{2t-32},\\
        \#\left\{
            \alpha\in\FF_2^{32}\setminus\{0\}
            \mid L_{\alpha}=t2^{59}+2^{44}+1
        \right\}
        &=2^{2t-31},
    \end{aligned}
    \end{equation*}
    for $16\le t<32$. For \texttt{PCG64}, it is
    \[  \#\left\{
            \alpha\in\FF_2^{64}\setminus\{0\}
            \mid L_{\alpha}=(128-j)2^{121}+1
        \right\}=2^{64-j}, \]
    for $1\le j\le 64$. In particular, each individual output bit has linear complexity $2^{64}-2^{59}+2^{44}+1$ for \texttt{PCG32} and $2^{128}-2^{121}+1$ for \texttt{PCG64}.
\end{corollary}

These results show that every fixed nonzero linear combination of the output bits has linear complexity at least $2^{63}+1$ for \texttt{PCG32} and $2^{127}+1$ for \texttt{PCG64}, implying that every nonzero linear projection of the output has least period $2^{64}$ for \texttt{PCG32} and $2^{128}$ for \texttt{PCG64}. Indeed, the least period divides $2^p$, and the linear complexity cannot exceed the least period. These bounds account for cancellations between output coordinates, which are not controlled by the complexities of the individual bit sequences alone. In the next section, we use the gaps in these spectra to exclude short affine relations involving different output coordinates at different times.

%%%%%%%%%%%%%%%%%%%%%%%%%%%%%%%%%%%%%%%%%%%%%%%%%%
\section{Affine relations in consecutive output blocks}
\label{sec:windows}

The spectrum in the preceding section concerns projections of one output word. We now use the separation between its complexity values to study relations involving several output words. For a $2^{p}$-periodic sequence $(Y_n)_{n\ge 0}$ in $\FF_2^w$, an affine relation of length $d$ is an identity
\begin{align}\label{eq:affine_relation}
    \sum_{t=0}^{d-1}\alpha_t\cdot Y_{n+t}=\varepsilon \qquad \text{for every $n\ge 0$}, \qquad \alpha_t\in \FF_2^w, \quad \varepsilon\in \FF_2,
\end{align}
where the vectors $\alpha_0,\ldots,\alpha_{d-1}$ are not all zero. The vector $\alpha_t$ may be chosen independently at each time. This includes relations mixing arbitrary output coordinates and time shifts.

\begin{lemma}\label{lem:gap}
    Let $G\ge 1$ be an integer. Suppose that $L_{\alpha}=\LC((\alpha\cdot Y_n)_{n\ge 0})>G$ for every nonzero $\alpha\in \FF_2^w$, and that any two distinct values among the $L_{\alpha}$ differ by at least $G$. Then no affine relation \eqref{eq:affine_relation} exists for $1\le d\le G$.
\end{lemma}

\begin{proof}
    Put $s^{(\alpha)}=(\alpha\cdot Y_n)_{n\ge 0}$. Using $\Ecal=\Delta+1$, the left-hand side of \eqref{eq:affine_relation}, viewed as a sequence in $n$, is
    \[ \sum_{t=0}^{d-1}\Ecal^t s^{(\alpha_t)} = \sum_{t=0}^{d-1}\sum_{k=0}^{t}\binom{t}{k}\Delta^k s^{(\alpha_t)} = \sum_{k=0}^{d-1}\Delta^k s^{(\beta_k)},\qquad \beta_k=\sum_{t=k}^{d-1}\binom{t}{k}\alpha_t. \]
    The transformation from $(\alpha_t)_t$ to $(\beta_k)_k$ is triangular with ones on the diagonal. It is therefore invertible, so at least one $\beta_k$ is nonzero when the vectors $\alpha_0,\ldots,\alpha_{d-1}$ are not all zero.

    For each nonzero $\beta_k$, we have $k\le d-1<G<L_{\beta_k}$. Hence \eqref{eq:LC_for_Delta} gives
    \[ \LC(\Delta^k s^{(\beta_k)}) = L_{\beta_k}-k. \]
    These complexities are pairwise distinct. Indeed, equality for $k\ne \ell$ would imply
    \[ 0 < |L_{\beta_k}-L_{\beta_{\ell}}|= |k-\ell|\le d-1<G.\]
    This contradicts the separation assumption. The complexity of the sum is therefore the largest complexity of its nonzero summands. Moreover, each such complexity is at least $\min_{\alpha\ne 0}L_{\alpha}-(d-1)>1$. The sum can consequently be neither the zero sequence nor the constant-one sequence, whose linear complexities are $0$ and $1$, respectively. 
\end{proof}

For a fixed $d$, consider the set of output blocks over one period
\[ \Bcal_d = \{(Y_n,\ldots,Y_{n+d-1})\mid 0\le n<2^p\}\subseteq \FF_2^{wd}. \]
An affine relation \eqref{eq:affine_relation} exists if and only if $\Bcal_d$ is contained in an affine hyperplane. Equivalently, there is no such relation if and only if the affine span of $\Bcal_d$ is the whole space $\FF_2^{wd}$.

\begin{corollary}\label{cor:gap}
    Under the assumptions of Theorem~\ref{thm:LC_distribution}, the set $\Bcal_d$ has full affine span for every $1\le d\le Q$. In particular, this holds for $d\le 2^{44}$ for \texttt{PCG32} and for $d\le 2^{121}$ for \texttt{PCG64}.
\end{corollary}

\begin{proof}
    In increasing order, the distinct complexity values in \eqref{eq:LC_distribution} are separated by gaps $Q$ and $D-Q$. Since $b<m$, we have $Q\le D/2$, and hence every gap is at least $Q$. The minimum complexity is $2^{p-1}+1>Q$. Thus, Lemma~\ref{lem:gap} with $G=Q$ proves the claim.
\end{proof}

Under the assumptions of Theorem~\ref{thm:LC_distribution}, we can also give an upper bound on the first possible relation length. Let $d_*$ be the least $d$ for which an affine relation \eqref{eq:affine_relation} exists, and write $L_{\max}=\max_{\alpha\ne 0}L_{\alpha}$. The $2^p$ binomial sequences $B_0,\ldots,B_{2^p-1}$ used in the proof of Lemma~\ref{lem:LC_W} have distinct linear complexities and are therefore linearly independent by \eqref{eq:LC_for_sum}. They form a basis of the space of $2^p$-periodic binary sequences, which has dimension $2^p$. Since $\Delta B_j = B_{j-1}$ for $j\ge 1$, 
\[ \ker \Delta^{L_{\max}} = \spanop \left\{ B_0,\ldots,B_{L_{\max}-1}\right\},  \]
and this space has dimension $L_{\max}$. Every coordinate sequence, every time shift of a coordinate sequence, and the constant-one sequence belong to this kernel. Thus, the $wd+1$ sequences occurring in a possible affine relation are linearly dependent whenever $wd\ge L_{\max}$. Such a dependence must involve at least one coordinate sequence, because the constant-one sequence is nonzero. Together with Corollary~\ref{cor:gap}, this gives
\[ Q+1\le d_*\le \left\lceil \frac{L_{\max}}{w}\right\rceil. \]

For the two PCG variants, these bounds become
\begin{align*}
 2^{44}+1 & \le d_*^{(32)} \le 31\cdot2^{54}+2^{39}+1,\\
 2^{121}+1 & \le d_*^{(64)} \le 127\cdot2^{115}+1.
\end{align*}
For \texttt{PCG64}, the upper bound is less than twice the lower bound.

\begin{remark}\label{rem:gap-sharpness}
The bound in Lemma~\ref{lem:gap} is sharp in general. Let $G\ge1$ be an integer and choose a power of two $N>2G$. Using the binomial sequences $B_j$ introduced above, consider the $N$-periodic sequence
\[
    Y_n=\bigl(B_G(n),B_{2G}(n)\bigr)\in\mathbb F_2^2.
\]
Its three nonzero linear projections have linear complexities $G+1$, $2G+1$, and $2G+1$. Thus the hypotheses of Lemma~\ref{lem:gap} hold with gap $G$.

On the other hand, $\Delta^G B_{2G}=B_G$ gives
\[
    B_G(n)+\sum_{t=0}^{G}\binom{G}{t}B_{2G}(n+t)=0
    \qquad\text{for every }n\ge0,
\]
where the binomial coefficients are reduced modulo two. This is a nontrivial relation of length $G+1$. Together with Lemma~\ref{lem:gap}, it follows that the least length of an affine relation is exactly $G+1$.
\end{remark}

\begin{remark}\label{rem:span-not-uniform}
Full affine span does not imply a uniform distribution of output blocks. For example, three consecutive \texttt{PCG32} words have full affine span in $\FF_2^{96}$, but at most $2^{64}$ distinct values occur over a period. Furthermore, the spectra and the bounds on affine relations remain valid if the state transition is replaced by $T(x)=x+1\bmod2^{64}$ while the \texttt{PCG32} output function is kept unchanged. This output function depends only on state bits $27,\ldots,63$ and is therefore constant on each interval of states $\{k2^{27},\ldots,(k+1)2^{27}-1\}$. These examples explain why a separate analysis is needed to estimate correlations between consecutive outputs.
\end{remark}

%%%%%%%%%%%%%%%%%%%%%%%%%%%%%%%%%%%%%%%%%%%%%%%%%%
\section{Walsh bounds for consecutive outputs of \texttt{PCG32}}
\label{sec:walsh}

The preceding results concern identities over a full period. We now study how close a particular projection of two consecutive outputs is to the uniform distribution. The value of the LCG multiplier enters this analysis. Throughout this section, we focus on \texttt{PCG32} with
\begin{align}\label{eq:LCG2}
    a = 6364136223846793005,\qquad F(x)=ax+c\pmod {2^{64}},\qquad \text{$c$ odd and fixed.}
\end{align}
We regard the initial state as uniformly distributed on $\ZZ/2^{64}\ZZ$. Since $F$ is a single cycle, this is equivalent to averaging over all starting positions in a full period.

Let $Y(x)$ be the output word defined in \eqref{eq:PCG32}. We write
\[ e(x)=\sum_{j=0}^{15}Y(x)_{2j},\qquad o(x)=\sum_{j=0}^{15}Y(x)_{2j+1},\qquad \pi(x)=e(x)+o(x), \]
for the parities of its even-position bits, odd-position bits, and all bits, respectively. These projections are convenient because an even rotation preserves the two parity classes, whereas an odd rotation interchanges them. For $f,g\in \{e,o,\pi\}$, define
\begin{align}\label{eq:def_Gamma}
    \Gamma_{fg}=\frac{1}{2^{64}}\sum_{x=0}^{2^{64}-1}(-1)^{f(x)+g(F(x))}.
\end{align}
These are Walsh correlations: they measure averages of binary linear projections of the two consecutive output words, with $0$ and $1$ mapped to $1$ and $-1$. In particular, $\Gamma_{fg}=0$ means that $f(x)+g(F(x))$ takes the two binary values equally often over the full state space.

We consider the four-bit random vector
\[ V = (e(x),o(x),e(F(x)), o(F(x)))\in \FF_2^4. \]
For probability measures $\mu,\nu$ on $\FF_2^4$, their total variation distance is
\[ d_{\mathrm{TV}}(\mu,\nu) = \frac{1}{2}\sum_{v\in \FF_2^4}\left|\mu(v)-\nu(v) \right|.  \]
Here and below, $\Law(V)$ denotes the distribution of $V$, and $\Unif(\FF_2^4)$ denotes the uniform distribution on $\FF_2^4$.

\begin{theorem}\label{thm:walsh}
    For every fixed odd increment $c$ in \eqref{eq:LCG2}, $|\Gamma_{fg}|\le \mathsf B_{fg}$ for all $f,g\in \{e,o,\pi\}$, where
    \begin{align}\label{eq:matrix_B}
        \mathsf B=\frac{1}{2^{59}}\begin{pmatrix}
        22964317012720 & 22964317012720 & 13511348907120 \\
        22964317012720 & 22964317012720 & 13511348907120 \\
        19460155557360 & 19460155557360 & 4351432586319 
    \end{pmatrix}
    \end{align}
    has its rows and columns ordered as $(e,o,\pi)$. Consequently, 
    \begin{align}
        |\Gamma_{\pi\pi}| & < 7.549 \times 10^{-6},\label{eq:Walsh_result_1}\\
        d_{\mathrm{TV}}(\Law(V),\Unif(\FF_2^4)) & < 4.946\times 10^{-5},\label{eq:Walsh_result_2}\\
        \max_{v\in \FF_2^4}\left| \Pr(V=v)-\frac{1}{16}\right| & < 1.759\times 10^{-5}.\label{eq:Walsh_result_3}
    \end{align}
\end{theorem}

The proof reduces the sums over $2^{64}$ states to cyclic correlations of length $2^{19}$ and $2^{24}$. The latter are evaluated using exact integer arithmetic. We first control the number of lower states giving each carry in the LCG update, and then derive the required correlations. The computations certifying the finite sums are described in Section~\ref{subsec:comput}.

\begin{remark}
    The bounds in Theorem~\ref{thm:walsh} remain valid for arbitrary increments $c$ when the initial state is uniform on the full state space. Indeed, $F$ is a permutation for every $c$ because $a$ is odd, and the carry-count estimates used below are uniform in $c$. The restriction to odd $c$ is needed only for the interpretation as an average over a single cycle containing all states.
\end{remark}

\subsection{Counting the carries in the state transition}
\label{subsec:counting}
For an integer $k$ with $1\le k\le 64$, we write
\begin{equation}\label{eq:LCG_decomposition}
    x=u+2^kv, \qquad 0\le u<2^k, \qquad 0\le v<N_k\coloneqq 2^{64-k}.
\end{equation}
Writing $F(x)=u'+2^kv'$ in the same way gives
\begin{equation}\label{eq:LCG_decomposition2}
    \begin{aligned}
    & u'=au+c \pmod {2^{k}}, \qquad v'=A_kv+t_k(u) \pmod {N_k},\\
    & A_k = a\bmod {N_k},\qquad t_k(u)=\left\lfloor \frac{au+c}{2^k}\right\rfloor \bmod {N_k}
    \end{aligned}
\end{equation}
Thus, once $u$ is fixed, the update of the upper state $v$ is an affine permutation with a shift $t_k(u)$. We call
\[ n_{k,t}=\#\left\{ 0\le u<2^k\mid t_k(u)=t\right\},\qquad 0\le t<N_k,\]
the multiplicity of the carry $t$. Its average over $t$ is $2^k/N_k$. The following elementary interval-counting bound controls its deviation from this average.

\begin{lemma}\label{lem:discrepancy}
    Let $\alpha\in \QQ$, and let $q$ be the denominator of a continued-fraction convergent of $\alpha$ other than its final, exact convergent. For every $\theta\in \RR$ and every half-open interval $I$ on the circle $\RR/\ZZ$, we have
    \[ \left| \#\left\{ 0\le j<q\; \mid\; \theta+j\alpha \pmod 1\in I\right\} -q|I|\right| \le 2. \]
    If $L=\sum_{i}b_iq_i$, where the $b_i$ are nonnegative integers, and the $q_i$ are such convergent denominators, the corresponding error for $L$ consecutive points is at most $2\sum_{i}b_i$.
\end{lemma}

\begin{proof}
    Let $r/q$ be the convergent in question, and let $q'$ be the next convergent denominator. Since $q'\ge q$, the continued-fraction estimate $|\alpha-r/q|\le 1/(qq')$ gives
    \[  |j\alpha-jr/q| \le \frac{q-1}{qq'} <\frac{1}{q}, \qquad 0\le j<q.
    \]
    The displacement from the grid point $\theta+jr/q$ to the corresponding point $\theta+j\alpha$ is
    \[  (\theta+j\alpha)-(\theta+jr/q) =j(\alpha-r/q). \]
    Since $j\ge0$, these displacements are all nonnegative or all nonpositive, according to the sign of $\alpha-r/q$. Since $r$ and $q$ are coprime, the points $\theta+jr/q\pmod1$ form an equally spaced grid. Partition the circle into its $q$ half-open grid cells, taking each cell in the direction of the displacements from its grid point and including that endpoint. Each cell then contains exactly one of the points $\theta+j\alpha\pmod1$, namely the point associated with its grid endpoint.

    A cell contained in $I$ contributes one to both the point count and $q|I|$, while a cell disjoint from $I$ contributes zero to both. Only the cells meeting the two endpoints of $I$ can contribute an error, of absolute value at most one each. This proves the first bound.

    To obtain the second bound, partition the $L$ consecutive points into $b_i$ blocks of length $q_i$ and apply the first bound to each block with its appropriate starting point.
\end{proof}

Let $\{z\}=z-\lfloor z\rfloor$ denote the fractional part. The condition $t_k(u)=t$ is equivalent to
\[ \left\{\frac{au+c}{2^{64}}\right\}\in \left[ \frac{t}{N_k}, \frac{t+1}{N_k}\right).  \]
We may therefore apply Lemma~\ref{lem:discrepancy} with $\alpha=a/2^{64}$ and $\theta=c/2^{64}$. We will use the split $k=40$ for the complete-word parity and $k=45$ for the remaining correlations, as explained below. For each $L\in\{2^{40},2^{45}\}$, we express $L$ as a sum of denominators of the nonfinal convergents of $\alpha$ by repeatedly subtracting the largest such denominator not exceeding the current remainder, until the remainder is zero. Repetitions are allowed. The accompanying programs verify that the resulting decompositions of $2^{40}$ and $2^{45}$ contain $83$ and $48$ summands, respectively. Thus, the second part of Lemma~\ref{lem:discrepancy} gives interval-count errors of at most $2\cdot83=166$ and $2\cdot48=96$, respectively. Consequently, 
\begin{align}\label{eq:bound_n_t}
    n_{40,t}\le 2^{16}+166,\qquad n_{45,t}\le 2^{26}+96
\end{align}
for every $t$ and every $c$. This is the step that makes the subsequent bounds uniform in the increment.

\subsection{The parity of the complete output word}
Rotation preserves the parity of a word. By \eqref{eq:parity_PCG32}, \[ \pi(x) = \sum_{i=27}^{44}x_i+\sum_{i=59}^{63}x_i. \]
For this correlation, we use the decomposition~\eqref{eq:LCG_decomposition} with $k=40$, keeping bits $x_{40},\ldots,x_{44}$ in the upper-state factor together with the rotation bits $x_{59},\ldots,x_{63}$. This allows cancellations involving these five additional bits to be taken into account before absolute values are taken. The resulting $2^{24}$-point calculation gives a smaller bound for $\Gamma_{\pi\pi}$ than the $2^{19}$-point calculation with $k=45$ reported in Table~\ref{tab:certificates}. With this split, we have
\[ (-1)^{\pi(x)}=\eta(u)\beta(v),\qquad \eta(u)=(-1)^{\sum_{j=27}^{39}u_j}, \qquad \beta(v)=(-1)^{\parity(v\bmod 32)+\parity(\lfloor v/2^{19}\rfloor)} . \]
Here $0\le v<2^{24}$, and $A_{40}=a \bmod {2^{24}}= 9797421$. For $0\le t<2^{24}$, define the integer correlation
\[ S(t)=\sum_{v=0}^{2^{24}-1}\beta(v)\beta(A_{40}v+t \pmod {2^{24}}).\]
For a fixed lower state $u$, the factors $\eta(u)$ and $\eta(u')$ do not depend on $v$. Hence
\[ \Gamma_{\pi\pi}=\frac{1}{2^{64}}\sum_{u=0}^{2^{40}-1}\eta(u)\eta(u')S(t_{40}(u)).\]
Taking absolute values and grouping equal carries yields
\begin{align}\label{eq:bound_Gamma_pi_pi}
    |\Gamma_{\pi\pi}|\le \frac{1}{2^{64}}\sum_{t=0}^{2^{24}-1}n_{40,t}|S(t)|.
\end{align}
The exact finite computation in Section~\ref{subsec:comput} gives
\begin{align}\label{eq:sum_S_t}
    \sum_{t=0}^{2^{24}-1}|S(t)| = 2119354704.
\end{align}
Combining \eqref{eq:bound_n_t}, \eqref{eq:bound_Gamma_pi_pi}, and \eqref{eq:sum_S_t}, we obtain
\begin{align}\label{eq:bound_Gamma_pi_pi_2}
    |\Gamma_{\pi\pi}|\le \frac{(2^{16}+166)2119354704}{2^{64}}=\frac{4351432586319}{2^{59}}.
\end{align}

\subsection{Even- and odd-position parities}
For the remaining correlations, we use $k=45$, placing bits $x_{27},\ldots,x_{44}$ in the lower state and the rotation bits $x_{59},\ldots,x_{63}$ in the upper state. This split leads to $2^{19}$-point correlations involving the five upper-state sign functions derived below. Here $N_{45}=2^{19}$, and the rotation count is $r=\lfloor v/2^{14}\rfloor$. Define
\[ A(u)=\sum_{j=0}^{8}u_{27+2j},\qquad B(u)=\sum_{j=0}^{8}u_{28+2j},\qquad \delta(u)=A(u)+B(u). \]
Write $r=\sum_{j=0}^{4}r_j2^j$. Before the rotation, the parities of the even- and odd-position output bits are
\[ A(u)+r_0+r_2+r_4\quad \text{and}\quad B(u)+r_1+r_3, \]
respectively. Each state bit $x_i$ with $45\le i\le58$ occurs at positions $i-27$ and $i-45$ of the unrotated word. Since these positions have the same parity, the two contributions cancel in the corresponding parity sum. A rotation by an even number leaves these two parities in place, whereas a rotation by an odd number interchanges them. It follows that
\[ e(x)=A(u)+e_{\delta(u)}(r),\qquad o(x)=B(u)+o_{\delta(u)}(r), \]
where, for $\delta\in \FF_2$,
\begin{align}\label{eq:e_o_delta}
    e_{\delta}(r)=\begin{cases}
        r_2+r_4, &  r_0=0,\\
        \delta+ r_1+r_3, & r_0=1,
    \end{cases}
    \qquad
    o_{\delta}(r)=e_{\delta}(r)+\parity(r).
\end{align}
For every fixed $r$, the pair $(e(x),o(x))$ is therefore $(A(u),B(u))$ up to an interchange and the addition of constants. Since $A$ and $B$ are nonzero parities on disjoint sets of lower-state bits, they are independent and uniform under a uniform lower state $u$. Thus $(e(x),o(x))$ is uniform on $\FF_2^2$. The same holds at the next state, because $F$ is a permutation.

For $0\le v<2^{19}$, define the five sign functions
\[
 \begin{aligned}
 \beta_{e,\delta}(v)
   &=(-1)^{e_\delta(\lfloor v/2^{14}\rfloor)},&
 \beta_{o,\delta}(v)
   &=(-1)^{o_\delta(\lfloor v/2^{14}\rfloor)},\qquad \delta\in\FF_2,\\
 \beta_\pi(v)&=(-1)^{\parity(\lfloor v/2^{14}\rfloor)}.
 \end{aligned}
\]
Set $\beta_{\pi,\delta}=\beta_\pi$ for both choices of $\delta$. Equation~\eqref{eq:e_o_delta} expresses $(-1)^{f(x)}$, for $f\in\{e,o,\pi\}$, as one of these upper-state functions multiplied by a sign depending only on $u$. The choice of function depends on $\delta(u)$. At the next state, it depends on $\delta(u')$.

With $A_{45}=a\bmod2^{19}=360237$, put
\begin{equation}\label{eq:envelope}
 H_{fg}(t)=\max_{\delta,\delta'\in\FF_2}
 \left|\sum_{v=0}^{2^{19}-1}
 \beta_{f,\delta}(v)
 \beta_{g,\delta'}(A_{45}v+t\pmod{2^{19}})\right|.
\end{equation}
The redundant choices for $\pi$ do not change this maximum. Applying \eqref{eq:LCG_decomposition2} and the triangle inequality as above gives
\[
 |\Gamma_{fg}| \le \frac{1}{2^{64}}\sum_{u=0}^{2^{45}-1}H_{fg}(t_{45}(u))
 =\frac{1}{2^{64}}\sum_{t=0}^{2^{19}-1}n_{45,t}H_{fg}(t).
\]
It is essential here that the maximum in \eqref{eq:envelope} is taken separately for each $t$, since the choices of $\delta$ and $\delta'$ depend on the lower state. Using \eqref{eq:bound_n_t}, we obtain
\begin{equation}\label{eq:envelope-bound}
    |\Gamma_{fg}|\le\frac{2^{26}+96}{2^{64}}\sum_{t=0}^{2^{19}-1}H_{fg}(t).
\end{equation}
The exact values of the sums are given in Table~\ref{tab:certificates}. They yield the first eight entries of \eqref{eq:matrix_B}; for the last entry we use the stronger bound \eqref{eq:bound_Gamma_pi_pi_2}.

\begin{table}[htbp]
\centering
\caption{Exact integer sums for the $2^{19}$-point correlations.
The last row provides an alternative bound for $\Gamma_{\pi\pi}$;
\eqref{eq:bound_Gamma_pi_pi_2} gives the smaller value used in the theorem.}
\label{tab:certificates}
\begin{tabular}{lrr}
\toprule
Projection pairs $(f,g)$ & $\max_t H_{fg}(t)$ & $\sum_tH_{fg}(t)$\\
\midrule
$(e,e),(e,o),(o,e),(o,o)$ & 60 & 10950224\\
$(e,\pi),(o,\pi)$ & 48 & 6442704\\
$(\pi,e),(\pi,o)$ & 72 & 9279312\\
$(\pi,\pi)$ & 100 & 12672560\\
\bottomrule
\end{tabular}
\end{table}

\begin{proof}[Completion of the proof of Theorem~\ref{thm:walsh}]
The bounds on the nine correlations have now been established, subject to the exact finite computations described below. To obtain the two distribution bounds, let $\mu(v)=\Pr(V=v)$ and define its Walsh coefficients by
\[
 \widehat\mu(\lambda)=\sum_{v\in\FF_2^4}\mu(v)(-1)^{\lambda\cdot v},\qquad
 \lambda\in\FF_2^4.
\]
The two pairs of coordinates of $V$ have uniform marginal distributions. Consequently, every coefficient with a nonzero mask supported on just one pair vanishes. The remaining nine nonconstant coefficients are precisely the $\Gamma_{fg}$ in \eqref{eq:def_Gamma}.

Walsh inversion gives
\[
 \mu(v)-\frac1{16}
 =\frac1{16}\sum_{\lambda\ne0}\widehat\mu(\lambda)
                                  (-1)^{\lambda\cdot v},
\]
and Parseval's identity gives
\[
 \sum_{v\in\FF_2^4}\left|\mu(v)-\frac1{16}\right|^2
   =\frac1{16}\sum_{f,g\in\{e,o,\pi\}}\Gamma_{fg}^2.
\]
The triangle inequality in the first identity and the Cauchy--Schwarz inequality in the second imply
\begin{equation}\label{eq:walsh-to-tv}
 \begin{aligned}
 \max_v\left|\mu(v)-\frac1{16}\right|
   &\le\frac1{16}\sum_{f,g\in\{e,o,\pi\}}\mathsf B_{fg},\\
 d_{\mathrm{TV}}(\Law(V),\Unif(\FF_2^4))
   &\le\frac12\left(\sum_{f,g\in\{e,o,\pi\}}
                                   \mathsf B_{fg}^2\right)^{1/2}.
 \end{aligned}
\end{equation}
Substituting \eqref{eq:matrix_B} yields \eqref{eq:Walsh_result_2} and \eqref{eq:Walsh_result_3}. The displayed strict decimal inequalities, including \eqref{eq:Walsh_result_1}, are verified by rational arithmetic; for the total variation bound we compare the squares of both sides.
\end{proof}

\subsection{Exact finite computations}\label{subsec:comput}
We describe how to reproduce the integer sums used in the proof. Let $f,g$ be integer-valued functions on $\ZZ/N\ZZ$, where $N$ is either $2^{19}$ or $2^{24}$, and let $A$ be the corresponding odd multiplier. Define $U$ by $U(-Av)=f(v)$. This specifies $U$ at every argument because multiplication by $-A$ is a permutation modulo $N$. The cyclic convolution of $U$ and $g$ is
\[
 (U*g)(t)=\sum_{z\in\ZZ/N\ZZ}U(z)g(t-z)
         =\sum_{v\in\ZZ/N\ZZ}f(v)g(Av+t).
\]
Thus all shifts of a correlation can be computed at once by a number-theoretic transform, the analogue of a discrete Fourier transform over a finite field.

For $N=2^{19}$, we use the prime $998244353$ and primitive root $3$; for $N=2^{24}$, we use the prime $2013265921=15\cdot2^{27}+1$ and primitive root $31$. In both cases, $N$ divides the prime minus one, and the prime is greater than $2N$. Every correlation of the sign functions lies in $[-N,N]$. Its residue modulo the prime therefore determines the integer value uniquely, by choosing the representative closest to zero. The sums of absolute values and the pointwise maxima are then computed with integers.

The two C++ programs and the Python verifier are provided as ancillary files accompanying the arXiv version of this paper. The C++ programs verify the primality and transform parameters, compute the correlations at every shift, and check a maximizing shift by a direct summation for each pair of functions. In the $2^{24}$-point calculation, the maximum absolute correlation is $616$, first attained at $t=1428666$ with $S(t)=-616$. The programs also verify \eqref{eq:e_o_delta} for each of the $32$ choices of the rotation bits. For each choice, they test the zero vector and the $59$ unit vectors in the remaining state positions $0,\ldots,58$. Both sides are affine in these $59$ bits when the rotation is fixed, so this verifies the identity for every state.

The Python verifier independently expands the PCG output functions in ANF and computes the projection spectra by binary elimination. It also checks the numbers of summands in the decompositions described in Section~\ref{subsec:counting}, as well as all final decimal inequalities in Theorem~\ref{thm:walsh}, using rational arithmetic. These computations certify the reduced finite sums and the resulting bounds; no enumeration of the full $2^{64}$-state cycle is required.

%%%%%%%%%%%%%%%%%%%%%%%%%%%%%%%%%%%%%%%%%%%%%%%%%%
\section{Concluding remarks}
\label{sec:conclusion}

We have determined the linear complexity spectrum of a class of output transformations with state-dependent rotations and applied the result to \texttt{PCG32} and \texttt{PCG64}. By considering all nonzero linear projections, the spectrum accounts for cancellations between different output coordinates. Its gaps then give lower bounds on the length of an affine relation involving arbitrary output bits and time shifts. The argument applies to every compatible single-cycle state transition.

The Walsh bounds address the distribution of selected projections of two consecutive \texttt{PCG32} outputs. Here the multiplier of the underlying LCG enters the analysis through carry counts and finite cyclic correlations. The resulting bounds are uniform over all fixed odd increments and are certified by integer computations. Together, the two parts of the analysis distinguish the exact linear structure of the output sequence from quantitative dependence between its outputs.

Several questions remain. The exact first window length admitting an affine relation is not yet determined, although the bounds for \texttt{PCG64} differ by less than a factor of two.  For the quantitative analysis, it would be of interest to obtain bounds for a wider class of output projections, for longer time lags, and for \texttt{PCG64}. Estimates over finite prefixes of the output sequence would also be useful for applications, where only a small part of the full period is used.

%%%%%%%%%%%%%%%%%%%%%%%%%%%%%%%%%%%%%%%%%%%%%%%%%%
\section*{Funding}
The work of the author was supported by JSPS KAKENHI Grant Numbers JP26K00620 and JP26K22266.

%%%%%%%%%%%%%%%%%%%%%%%%%%%%%%%%%%%%%%%%%%%%%%%%%%
\section*{Acknowledgments and declaration of AI use}
The author thanks OpenAI for providing access to ChatGPT through the ChatGPT for Academic Researchers program.

The initial motivation for this work echoes von Neumann's well-known remark: ``Any one who considers arithmetical methods of producing random digits is, of course, in a state of sin'' \cite[p.~36]{N51}. The author began studying PCGs some years ago, looking for subtle but significant dependencies in their output sequences that might escape standard statistical test batteries. Progress remained limited for some time. Recently, fruitful discussions with OpenAI's ChatGPT helped the author develop the analysis presented in this paper. The initial search for potentially undesirable patterns thus led to positive theoretical results concerning exact affine relations and selected output correlations over a full period.

ChatGPT was used to assist with mathematical arguments, the development of verification code, literature searches, and manuscript preparation. The author takes full responsibility for the content of the paper.

\bibliographystyle{siam}
\bibliography{ref}

\end{document}